\documentclass[letterpaper,twocolumn,10pt]{article}
\usepackage{templates/usenix/usenix2019_v3}

\usepackage{etoolbox}
\makeatletter
\patchcmd{\@maketitle}{\vbox to 2.5in}{\vbox to 1.8in}{}{%
  \PackageError{main}{USENIX title-block patch failed}{%
    Check the title macro in the official style before updating this override.}}
\patchcmd{\@maketitle}{\vskip 2em}{\vskip 1.4em}{}{%
  \PackageError{main}{USENIX title-block top spacing patch failed}{%
    Check the leading skip in the official title macro.}}
\patchcmd{\@maketitle}{\par\vspace*{\fill}}{\par\vskip 0.6em\vspace*{\fill}}{}{%
  \PackageError{main}{USENIX title-block bottom spacing patch failed}{%
    Check the trailing skip in the official title macro.}}
\makeatother

\usepackage{tikz}
\usepackage{amsmath}
\usetikzlibrary{arrows.meta,backgrounds,calc,fit,positioning,shapes.geometric}
\usepackage[normalem]{ulem}
\usepackage{endnotes,microtype,xspace,fancyvrb,multirow}
\usepackage{xcolor}
\usepackage{balance}
\usepackage{pifont}
\usepackage{anyfontsize}
\usepackage{booktabs}
\usepackage{fp}
\usepackage{caption}
\usepackage{float}
\usepackage{codeblocks}
\usepackage{textcomp}
\usepackage{stmaryrd}
\usepackage{enumitem}
\usepackage{array}
\usepackage{wrapfig}
\usepackage{makecell}
\usepackage{stfloats}

\usepackage{subcaption}
\usepackage{tabularx}
\usepackage[T1]{fontenc}
\usepackage[libertine,tt=false]{libertine}
\usepackage{bbding}  
\usepackage{url}
\usepackage{colortbl}

\usepackage{layout}
\usepackage{multicol}
\usepackage{csquotes}

\usepackage{adjustbox}

\usepackage{xparse}
\usepackage{mathtools} %

\usepackage{amssymb}

\newcommand{\framework}{\textsc{Gyres}\xspace}
\newcommand{\sys}{VeroFS\xspace}
\newcommand{\spec}{\textsc{SysSpec}\xspace}

\newcommand{\TOAGENT}[1]{}

\newcommand{\codeword}[1]{\textcolor{black}{$\mathsf{#1}$}}

\newcommand{\myparagraph}[1]{\noindent\textbf{#1}}

\lstdefinelanguage{CoqStyle}{
    morekeywords={Require, Import, Section, Variable, Hypothesis, 
                  Theorem, Proof, Qed, Definition, Inductive,
                  Fixpoint, match, end, with},
    sensitive=true,
    morecomment=[s]{(*}{*)},
    morestring=[d]{"}
}

\begin{document}

\date{}

\newcommand{\papertitle}{From Developer Intent to Verified File Systems\texorpdfstring{\\}{ }%
  via Joint Code-and-Proof Generation}
\title{\papertitle}
\hypersetup{pdftitle={\papertitle}}

\author{
  {\normalfont
    Hengbin Zhang\textsuperscript{1,2},\quad
    Jiutao Mao\textsuperscript{1,2},\quad
    Yubin Xia\textsuperscript{1,2},\quad
    Dong Du\textsuperscript{\Envelope\,1,2}} \\[0.5ex]
  {\normalfont\normalsize
    \textsuperscript{1}\,Institute of Parallel and Distributed Systems, Shanghai Jiao Tong University} \\
  {\normalfont\normalsize
    \textsuperscript{2}\,Engineering Research Center for Domain-specific Operating Systems, Ministry of Education, China}
}

\maketitle

\begingroup
  \renewcommand{\thefootnote}{\Envelope}
  \footnotetext[1]{Corresponding author: Dong Du (\texttt{Dd\_nirvana@sjtu.edu.cn}).}
\endgroup

\begin{abstract}
Formal verification provides strong correctness guarantees for file systems, but building verified systems requires substantial manual effort.
Although automated verification approaches have eased the burden of writing proofs, developers still struggle to formulate formal specifications and build efficient, verifiable implementations.
As designs or correctness requirements evolve, they must repeatedly rework the implementation, specifications, and proofs.

This paper presents \emph{generative verified systems}, a new approach to building formally verified systems.
Instead of manually building a system and then verifying it, we generate both the implementation and its formal specifications from a higher-level specification that captures the developer's intent.
This approach is inspired by the observation that \emph{two implementations can behave identically yet differ sharply in how amenable they are to verification}.
Our insight is to make proof requirements explicit in the shared specification to guide code generation, while allowing revisions to both the implementation and formal specifications without violating that intent.
Based on this insight, we design \framework, an agentic framework for building and verifying file systems.
\framework develops code and proofs together, using verifier feedback to revise implementation choices and composing module guarantees into system-wide proofs.
We use \framework to build \sys, a Rust userspace file system, starting from a functionally correct core and evolving it to prove crash safety.
It runs real-world apps and achieves performance comparable to or better than hand-verified file systems.
Across three LLMs, \framework verifies every generated function and proves all system-level properties, using up to 81\% fewer tokens and raising the function verification rate by up to 32.6 percentage points compared with a two-stage baseline.
\end{abstract}

\section{Introduction}
\label{sec:intro}

File systems are essential OS components that persist application data and mediate access to storage.
Bugs in a file system can silently corrupt user data or leave metadata inconsistent after a crash~\cite{chen2015fscq,222585}, making strict correctness vital.
Achieving correctness is challenging because each FS operation may touch multiple components, including allocation, directories, files, paths, and locks, while preserving internal invariants and expected interface semantics across them.
Meanwhile, file systems continually evolve to support new features, workloads, and storage hardware~\cite{liu2026sysspec, 180726}.
Because a local code change can break assumptions relied on elsewhere, maintaining correctness over time remains difficult.

\begin{figure}[t]
  \centering
  \includegraphics[width=\columnwidth]{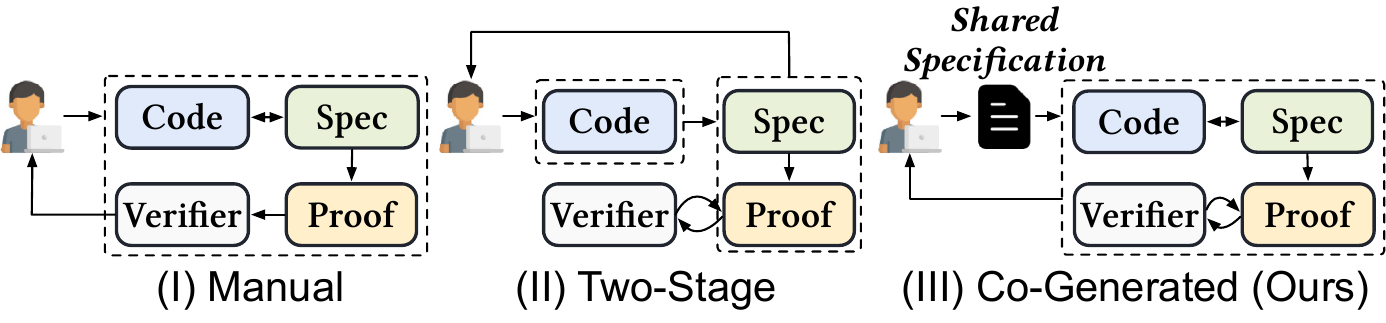}
  \captionsetup{justification=raggedright}
  \caption{\textbf{Three approaches to building verified systems.}}
  \label{fig:approach-comparison}
\end{figure}

Formal verification addresses this challenge with machine-checked proofs.
Systems such as FSCQ~\cite{chen2015fscq}, GoJournal~\cite{273703}, AtomFS~\cite{zou2019atomfs}, and RefFS~\cite{zou2024reffs} establish functional correctness, crash safety, and concurrency guarantees that testing alone cannot provide.
However, these systems follow a manual workflow in which developers handcraft both the implementation and proofs tailored to a specific design (\textbf{Approach I} in \autoref{fig:approach-comparison}).
Consequently, introducing a new design or a stronger correctness requirement often forces developers to rework the implementation, specifications, and proofs, making verified file systems costly to build and maintain.

Recent advances in large language models (LLMs)~\cite{claude-c-compiler,anthropic-formal-verification,deepmind-alphaproof-code} across code generation and formal verification open new possibilities for building verified systems.
The research community has shown that LLMs can generate complete systems~\cite{liu2026sysspec,kamahori2026vibeserve,wehrstein2026bespokeolap} and automate proofs for existing programs~\cite{yang2025autoverus,yang2026exverus,liu2026kverus,kaashoek2026extending}.
A natural way to combine both capabilities is a two-stage workflow: generate the system implementation first, then construct formal specifications and proofs afterward (\textbf{Approach II}).
However, decoupling code generation from verification works against building a verified system.
Crucially, we observe that \emph{two implementations can behave identically yet differ sharply in how hard they are to verify.}
Verification-agnostic code generated solely for functionality often couples unrelated state, leaks low-level details across modules, or uses constructs a verifier cannot handle.
Retrofitting proofs afterward can demand substantial implementation rewrites or stall verification altogether.

These limitations raise a fundamental question: \emph{can we generate a verified file system directly from developer intent, and keep it verified as requirements evolve, without manual proof engineering or post-hoc verification of arbitrary code?}
Achieving this for a file system poses three challenges.

\myparagraph{Challenge I: Formalizing design intent.}
Free-form natural language prompts leave corner cases and required properties ambiguous, forcing an LLM to guess.
Guiding code generation and formal verification together therefore requires a structured specification, yet the two tasks pull in opposing directions.
Code generation needs concrete operational guidance (e.g., data layouts and buffering) to produce efficient implementations, whereas verification needs abstract, solver-friendly formulations of system properties.
A shared specification must bridge both needs without burying proofs in low-level detail or leaving the implementation underspecified.

\myparagraph{Challenge II: Scaling to a complete verified system.}
In a complex system, cross-module dependencies make generating and verifying the entire codebase in one pass intractable.
Scaling up requires splitting the system into smaller modules, yet composing code and proofs is far harder than composing ordinary code.
For executable code, matching function signatures suffice for modules to call one another.
For verification, however, callers reason about a callee only through its proved specification.
Module interfaces must align function guarantees and shared invariants so local proofs compose into system-wide properties.

\myparagraph{Challenge III: Evolving the verified system consistently.}
As file systems evolve to add new features or stronger properties such as crash safety, keeping code, specifications, and proofs aligned is difficult.
Existing workflows modify one artifact first and must then trace its impact across the others.
A small code edit can break assumptions elsewhere and trigger extensive proof revisions, whereas proving a stronger property often demands new runtime mechanisms such as logging.
Practical evolution must therefore propagate updates across affected modules without regenerating the entire system or dropping earlier guarantees.

To tackle these challenges, we propose \emph{generative verified systems} (\textbf{Approach III}), which jointly generate executable code, formal specifications, and proofs from a shared specification of developer intent.
Our key insight is to \emph{make proof requirements explicit alongside operational behavior in the shared specification} so they guide implementation choices from the start.
Co-generation steers the system toward verification-amenable designs while allowing code and formal specifications to be refined together under verifier feedback.
Developers express high-level intent and review the generated specifications against it, while the framework automates verified generation and maintains guarantees during evolution.

To this end, we build \framework, an agentic framework with two core components.
First, to formalize design intent (\textbf{Challenge I}), it introduces the \framework DSL for verified code generation.
Drawing on prior specification designs for unverified code~\cite{liu2026sysspec}, it goes beyond operational behavior to also capture proof requirements.
Each module pairs a \emph{concrete state} for implementation data structures with an \emph{abstract state} for target properties, linked by \emph{equivalence predicates}.
Over these states, the DSL specifies operations via Hoare-style~\cite{10.1145/363235.363259} pre-conditions, post-conditions, and system algorithms, requiring every operation to preserve state equivalence and module invariants.

To scale to a complete system (\textbf{Challenge II}), the DSL divides the system into modules connected by \emph{rely-guarantee} interfaces across code and specifications.
It further introduces \emph{layer abstraction} to constrain cross-layer dependencies so upper-layer proofs avoid low-level details and stay tractable.
Finally, a \emph{correctness theorem} specifies end-to-end properties and composes module guarantees so the verifier checks the system as a whole.

Second, \framework provides a compilation and verification runtime for co-generation and consistent evolution (\textbf{Challenge III}).
Following the dependency graph, the runtime generates and verifies modules in \emph{bottom-up} order, using verifier feedback to refine code and proofs while exposing proved guarantees to callers.
When the specification evolves, the runtime identifies affected modules from the updated intent and regenerates and re-verifies only them bottom-up, reusing unaffected modules and proofs to keep the system continuously verified.

Although AI-assisted coding and verification have both been widely studied, in practice we still struggle to answer a central question: \emph{how can we, to some extent, trust that AI-generated implementations do the right thing?}
\framework does not simply generate or verify code; instead, it integrates verification with generation.
In doing so, it tries to answer this question from a broader perspective: in the AI era, formal verification can serve not only as a way to ensure correctness properties of code, but also as a way to build higher confidence in AI-generated code.

We evaluate \framework by building \sys, a Rust userspace file system verified with Verus~\cite{lattuada2024verus}.
From specifications in its DSL, \framework generates a functionally correct in-memory core and evolves it to prove crash safety and add POSIX features and optimizations.
Compared to LLM-based baselines, \framework is the only workflow to prove all system-level correctness theorems.
In the crash-safety evolution phase, it uses up to 81\% fewer tokens and raises the function verification rate by up to 32.6 percentage points compared with the two-stage baseline.
\sys passes standard test suites, runs unmodified applications, and achieves performance comparable to or better than that of hand-verified file systems.
To our knowledge, \framework is the first framework to generate and evolve formally verified systems end-to-end.

\section{Revisiting Formal Verification for Systems}
\label{sec:motivation}

\begin{table*}[t]
  \centering
  \footnotesize
  \newcommand{\interactiveMark}{\ding{108}}
  \newcommand{\assistedMark}{\ding{115}}
  \newcommand{\pushButtonMark}{\ding{110}}
  \newcommand{\workHeading}[2]{{\scriptsize\mbox{\textbf{#1}\,\cite{#2}}}}
  \newcolumntype{C}[1]{>{\centering\arraybackslash}#1}
  \setlength{\tabcolsep}{1.5pt}
  \renewcommand{\arraystretch}{1.05}
  \begin{adjustbox}{width=\textwidth}
  \begin{minipage}{1.05\textwidth}
  \centering
  \begin{tabularx}{\textwidth}{@{}c@{\hspace{4pt}}l@{\hspace{4pt}}>{\raggedright\arraybackslash}p{48pt}
      *{3}{C{X}} C{p{49pt}} *{3}{C{X}} C{p{51pt}} C{p{56pt}}@{}}
    \toprule
    \multicolumn{3}{@{}l}{}
      & \workHeading{seL4}{klein2009sel4}
      & \workHeading{FSCQ}{chen2015fscq}
      & \workHeading{Yggdrasil}{sigurbjarnarson2016yggdrasil}
      & \workHeading{CortenMM}{zhang2025cortenmm}
      & \workHeading{DaisyNFS}{chajed2022daisynfs}
      & \workHeading{IronFleet}{hawblitzel2015ironfleet}
      & \workHeading{Komodo}{ferraiuolo2017komodo}
      & \workHeading{VeriBetrKV}{hance2020veribetrkv}
      & \workHeading{Hyperkernel}{nelson2017hyperkernel} \\
    \multicolumn{3}{@{}l}{\textbf{Method}}
      & \interactiveMark
      & \interactiveMark
      & \pushButtonMark
      & \assistedMark
      & \interactiveMark\,\assistedMark
      & \assistedMark
      & \assistedMark
      & \assistedMark
      & \pushButtonMark \\
    \midrule
    \multirow{12}{*}{\smash{\rotatebox[origin=c]{90}{\textbf{Adaptation}}}}
    & \multirow{6.5}{*}{\textbf{Arch.}}
    & State\newline simplification
    & ---
    & Partition abstract disk state
    & Partition into logical disks
    & Remove software VMA tree
    & ---
    & ---
    & ---
    & Separate journal and tree regions
    & Separate kernel \& user spaces \\
    \cmidrule(l){3-12}
    & & Layered\newline abstraction
    & Delegate memory allocation policy
    & Hide crashes behind transactions
    & Expose transactional disk interface
    & Separate locking from operations
    & Expose sequential transaction API
    & Separate protocol from host code
    & ---
    & Model disk as tree nodes
    & --- \\
    \cmidrule(l){2-12}
    & \multicolumn{2}{@{}l}{\textbf{Code}}
    & Avoid local variable addresses
    & ---
    & Finitize loops and unlink
    & ---
    & ---
    & ---
    & Split long procedures
    & Use linear ownership types
    & Eliminate unbounded loops \\
    \midrule
    \addlinespace[4pt]
    \multirow{2}{*}[-1.5pt]{\smash{\rotatebox[origin=c]{90}{\textbf{Burden}}}}
    & \multicolumn{2}{@{}l}{V/C ratio}
    & $\approx$24.4$\times$
    & ---
    & 0.17$\times$
    & 5.17$\times$
    & 1.83$\times$
    & 7.95$\times$
    & 8.52$\times$
    & 7.20$\times$
    & 0.17$\times$ \\[3pt]
    & \multicolumn{2}{@{}l}{Human effort}
    & $\approx$11 PY
    & $\approx$1.5 yr$^\dagger$
    & ---
    & $\approx$8 PM
    & $\approx$3 PM
    & $\approx$3.7 PY
    & $\approx$2 PY
    & ---
    & $\approx$1 yr$^\dagger$ \\
    \addlinespace[4pt]
    \bottomrule
  \end{tabularx}
  \par\smallskip
  \interactiveMark~Interactive\quad
  \assistedMark~SMT-assisted\quad
  \pushButtonMark~Push-button SMT\qquad
  PY/PM:~person-years/months\quad
  $\dagger$:~team calendar time\par
  \end{minipage}
  \end{adjustbox}\par
  \captionsetup{belowskip=-10pt}
  \captionsetup{skip=8pt}
  \caption{\textbf{System adaptations and verification burden in nine systems.}
  Arch.\ denotes architectural changes, and V/C ratio is verification LOC (specifications, invariants, and proofs) over implementation LOC.}
  \label{tab:motiv-verification-patterns}
\end{table*}

\subsection{Approaches to Verifying Systems}

Across verified storage systems, distributed services, and OS kernels (\autoref{tab:motiv-verification-patterns}), existing approaches differ in manual proof effort, design freedom, and when the implementation is shaped relative to verification.

\myparagraph{Manual deductive verification.}
Interactive and SMT-assisted deductive verification require the heaviest manual proof effort.
Developers implement the system, formalize its intended behavior, and prove that the code satisfies it, revising all three until they agree.
In return, this approach preserves broad design freedom for complex system architectures and expressive properties.
With interactive theorem provers such as Coq and Isabelle/HOL, researchers have verified OS kernels and file systems, including seL4~\cite{klein2009sel4}, FSCQ~\cite{chen2015fscq}, AtomFS~\cite{zou2019atomfs}, and RefFS~\cite{zou2024reffs}, at the cost of tens to hundreds of thousands of lines of proof code.

SMT-assisted verifiers such as Dafny~\cite{leino2010dafny} and Verus~\cite{lattuada2024verus} ease this burden by integrating specifications and proof annotations into the programming language and delegating routine steps to an SMT solver.
Even so, developers still write pre-conditions, post-conditions, loop invariants, and proof hints by hand.
Verification code therefore remains several times larger than the implementation, keeping verification slow and labor intensive.

\myparagraph{Push-button verification.}
This approach eliminates handwritten proof scripts by encoding correctness as SMT satisfiability queries, keeping verification inputs far smaller than the implementation.
Systems such as Yggdrasil~\cite{sigurbjarnarson2016yggdrasil} and Hyperkernel~\cite{nelson2017hyperkernel} use this approach to verify crash-safe file systems and OS kernels automatically.
To keep solver queries tractable, however, developers must constrain the system to fit what the solver can check.
Alongside writing the formal specification, they reshape the design up front, for example by finitizing interfaces and avoiding unbounded loops.
Push-button verification therefore trades design and language flexibility for proof automation.

\myparagraph{LLM-assisted verification.}
Recent LLM agents can generate and check proofs for deductive verifiers to reduce manual proof effort.
Most workflows for real systems still start from an existing codebase and treat its implementation as fixed.
Automated pipelines directly infer formal specifications or synthesize proofs over existing codebases, including AutoVerus~\cite{yang2025autoverus}, KVerus~\cite{liu2026kverus}, and recent agentic verification frameworks~\cite{yang2025verusage,anthropic-formal-verification,deepmind-alphaproof-code}.
Meanwhile, dedicated proof frameworks such as MachCSL~\cite{kaashoek2026extending} rely on developers to guide full-system verification of complex codebases like the xv6 kernel, with AI agents assisting in proof generation.
In either workflow, developers must still write or extract formal specifications from fixed code, have little room to reshape the implementation for provability, and must repair proofs whenever the system evolves.
Emerging workflows instead co-generate code and proofs together~\cite{li2026p,agarwal2026inductive}, restoring freedom to shape code during synthesis, yet they still expect pre-written formal specifications and target standalone libraries or self-contained protocols.
Generating an entire multi-layer system alongside its formal specifications and proofs from high-level intent, and evolving it consistently, remains open.

\subsection{Why Verifying Systems Remains Hard}

Across these approaches, three observations explain why verified systems remain difficult to build and maintain.

\myparagraph{\underline{Observation I}: Correct code does not imply provable code.}
Two implementations can behave identically at runtime yet impose very different proof burdens.
Because a verifier tracks invariants across intermediate states and control paths, code written only for functionality or performance can stall solvers or inflate proofs.
Making a system provable therefore requires adapting the implementation, as summarized in \autoref{tab:motiv-verification-patterns}.
At the architectural level, developers simplify system state, by partitioning storage or eliminating redundant metadata, and introduce layered abstractions that hide low-level details.
For example, CortenMM~\cite{zhang2025cortenmm} removes the software VMA tree so memory management verifies directly over transactional page-table operations without synchronizing two metadata structures.
DaisyNFS~\cite{chajed2022daisynfs} confines concurrency and crash recovery to a lower transaction layer so upper file-system operations can verify sequentially.
At the code level, developers adapt implementation constructs to fit the verifier, such as avoiding pointers to local variables in seL4~\cite{klein2009sel4} or splitting long procedures in Komodo~\cite{ferraiuolo2017komodo}.

\myparagraph{\underline{Observation II}: Formal specifications must balance faithfulness and tractability.}
Even when an implementation behaves correctly, its formal specification governs both what a proof guarantees and whether the verifier can finish.
If the specification is too weak or omits environment behavior, verification can pass while serious bugs survive~\cite{fonseca2017empirical}, for example when unverified boundary code violates environment assumptions.
Conversely, exposing excessive low-level detail or solver-hostile encodings inflates proof cost until verification times out or forces developers to add trusted assumptions.
For instance, modeling disks with array theory stalled SMT solving in Yggdrasil~\cite{sigurbjarnarson2016yggdrasil} until developers switched to uninterpreted functions over block addresses and offsets.
A faithful, tractable specification must therefore capture intended properties at the right abstraction level.
However, inferring specifications backward from existing code rarely strikes this balance, because implementations mix intended guarantees with low-level mechanics and leave boundary assumptions implicit.

\myparagraph{\underline{Observation III}: Evolution breaks the code-spec-proof triad.}
Real systems change continuously, and keeping them verified requires updating the implementation, formal specification, and proofs together.
Because machine-checked proofs tie implementation details to top-level guarantees, both functional changes and stronger guarantees affect all three.
Adding features or optimizations can break existing proofs even when external behavior stays intact, and forces specification updates whenever semantics shift.
For example, evolving FSCQ~\cite{chen2015fscq} into DFSCQ~\cite{chen2017dfscq} to defer durability, bypass the log for data writes, and support \codeword{fsync} and \codeword{fdatasync} required a new tree-sequence specification alongside extensive implementation and proof revisions.
Conversely, proving a stronger guarantee rarely leaves the implementation untouched; it often requires code changes (such as logging for crash safety), richer specifications, and widespread proof rework.
Extending DFSCQ into SFSCQ~\cite{222567} to prove data confidentiality required adding permission checks and adapting the code for sealed blocks, along with a noninterference specification and tens of thousands of lines of proof repairs.

\subsection{Generative Verified Systems}

These three observations show that implementation, formal specification, and proof must be developed together as a system is built and evolves.
We propose \emph{generative verified systems}, an approach that co-generates executable code alongside its formal specifications and proofs from a shared high-level specification of developer intent.

\emph{With proof requirements explicit in this shared specification} (\textbf{Key Insight}), verification guides implementation choices up front, and both code and formal specifications can be revised together until proofs pass while remaining faithful to that intent.
Anchoring both initial generation and later updates to this shared intent keeps all three artifacts aligned and gives developers a clear reference for reviewing verified guarantees as the system evolves.

\section{Design Overview}
\label{sec:overview}

\begin{figure}[t]
  \centering
  \includegraphics[width=0.95\columnwidth]{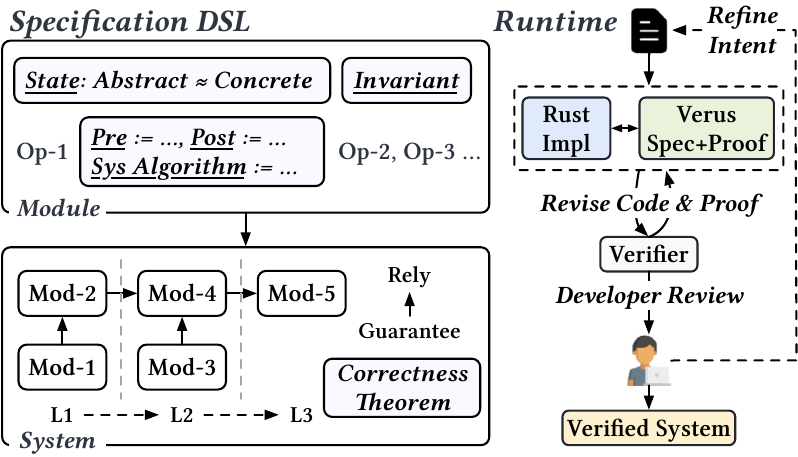}
  \caption{\textbf{The \framework framework.}
Its DSL specifies individual modules and composes them across layers under a correctness theorem.
The runtime compiles them into Rust code and Verus proofs using verifier feedback, and developers review the output to accept the system or refine intent.}
  \label{fig:gyres-overview}
\end{figure}

This paper presents \framework, which constructs system implementations and formal proofs together from a shared specification DSL.
\autoref{fig:gyres-overview} shows its two components: a Rust-embedded DSL and a compilation and verification runtime.
Together, they compile checked specifications into executable Rust code with Verus~\cite{lattuada2024verus} specifications and proofs, while developers review the generated formal specifications against the intended behavior.

\myparagraph{\underline{\framework DSL}: Specifying code and proof.}
Developers write specifications in the DSL by combining statically checked structural declarations with semantic clauses that link directly to Rust symbols.
Each module uses a concrete state to define its runtime data structures and an abstract state to model the logical information needed for verification.
Equivalence predicates describe the correspondence that operations must preserve between these states, covering both direct mappings and set-based relations for nondeterminism such as crash recovery.
Over these states, Hoare-style pre-conditions and post-conditions specify operation behavior, while optional system algorithms guide multi-step implementations.
Named invariants state well-formedness properties that initial states satisfy and relevant operations preserve at call boundaries (\autoref{sec:system-model}).

To build a complete system, the DSL divides it into modules and uses rely-guarantee reasoning~\cite{10.1145/2103656.2103711,zou2019atomfs,10.1145/1594834.1480922} to compose both code and proofs across module interfaces.
A module's public declarations form its \emph{guarantees}, while its \emph{rely} interface declares the modules it may depend on.
To structure system design and reduce verification burden, \emph{layer abstraction} groups modules into layers and permits acyclic dependencies only within the same layer or on lower layers.
Visibility rules hide opaque representations and private definitions from upper-layer proofs, so higher layers can reason over logical interfaces instead of low-level details.
Finally, to compose module proofs into a system-wide guarantee, developers write \emph{correctness theorems} that state end-to-end properties over the whole system (\autoref{sec:composition}).

\myparagraph{\underline{\framework runtime}: Compilation and verification.}
Starting from a specification in the DSL, a static front-end first validates it to catch structural errors before synthesis.
The runtime then compiles it into Rust code with Verus specifications and proofs, runs post-verification checks against the input specification, and relies on developers to review the generated formal specifications.
During compilation, \framework extracts an acyclic dependency graph from the modules and processes them from the bottom up.
For each module, it restricts the LLM input to the public interfaces of direct dependencies to preserve layer abstraction, then generates code and proofs and revises both from Verus feedback.
Once post-verification checks confirm specification conformance and reject proof escapes, the module exposes its proved guarantees to dependent modules.
After all required modules pass, \framework checks the Verus \codeword{proof} functions for the system's correctness theorems.

The same pipeline handles incremental evolution, whether to prove stronger properties such as crash safety or to add functionality and optimizations.
When the specification changes, the runtime compares the old and updated versions to keep private edits local and propagate interface or shared-state changes upward, freezing unaffected modules before re-checking the updated correctness theorems (\autoref{sec:verification-runtime}).

\myparagraph{\underline{\sys}: The formally verified generative file system.}
We use \framework to build \sys, a single-threaded, crash-safe Rust file system verified with Verus from specifications written in the DSL.
We first generate a minimal in-memory core verified for functional correctness.
We then evolve it in two stages, adding persistent storage and a write-ahead log (WAL) layer for crash safety through layered crash refinement before optimizing performance and persisting POSIX metadata.
The verified core runs in Linux userspace through a FUSE adapter and supports unmodified applications such as \codeword{git} and \codeword{gcc} (\autoref{sec:generation}).

\newsavebox{\inodeInsertStates}
\newsavebox{\inodeInsertSpec}
\newsavebox{\inodeInsertVerus}
\newlength{\inodeInsertPanelHeight}

\begin{figure*}[t]
\centering
\definecolor{inodeInsertType}{HTML}{A30943}
\definecolor{inodeInsertFunction}{HTML}{1914AD}
\definecolor{inodeInsertLogic}{HTML}{006537}
\definecolor{inodeInsertComment}{HTML}{326D70}
\lstdefinelanguage{figure-verus}{
  sensitive=true,
  alsoletter={_},
  morekeywords={pub,fn,struct,type,mod,impl,let,mut,ghost,bool},
  morekeywords=[2]{Directory,DirEntry,Path,Map,Name,NodeKind,Inode,Result,VeroFs,Error,Box,Vec,Self,Ok,Err},
  morekeywords=[3]{requires,ensures,proof,if,else,match,return,old,final},
  morekeywords=[4]{insert,dir_equiv,valid_fs_tree,valid_path,valid_name,inserted,locate_dir,contains,len,put,new},
  morecomment=[l]{//}
}
\lstdefinelanguage{figure-gyres-dsl}{
  sensitive=true,
  alsoletter={_},
  morekeywords={pub,fn,struct,type,mod,impl,mut,bool},
  morekeywords=[2]{Directory,DirEntry,Path,Map,Name,NodeKind,Inode,Result,VeroFs,Box,Vec,Self},
  morekeywords=[3]{module,concrete_state,abstract_state,equiv,invariant,op},
  morekeywords=[4]{insert,dir_equiv,valid_fs_tree},
  morecomment=[l]{///}
}
\lstset{
  basicstyle=\fontencoding{T1}\fontfamily{zi4}\fontsize{7.5pt}{8.5pt}\selectfont,
  numbers=left,
  numberstyle=\normalfont\fontsize{6pt}{9pt}\selectfont,
  numbersep=5pt,
  xleftmargin=13pt,
  keywordstyle=\color{inodeInsertType}\bfseries,
  keywordstyle=[2]\color{inodeInsertType},
  keywordstyle=[3]\color{inodeInsertLogic}\bfseries,
  keywordstyle=[4]\color{inodeInsertFunction},
  commentstyle=\fontfamily{zi4}\fontshape{scit}\selectfont\color{inodeInsertComment},
  columns=fullflexible,keepspaces=true,showstringspaces=false,
  literate={-}{{\char45}}1
           {`}{{\normalfont\fontfamily{zi4}\fontsize{7.5pt}{8.5pt}\selectfont\color{inodeInsertComment}\textasciigrave}}1
           {@pre}{{\normalfont\fontfamily{zi4}\fontsize{7.5pt}{8.5pt}\bfseries\color{inodeInsertLogic}@pre}}4
           {@post}{{\normalfont\fontfamily{zi4}\fontsize{7.5pt}{8.5pt}\bfseries\color{inodeInsertLogic}@post}}5,
  breaklines=false,aboveskip=0pt,belowskip=0pt
}

\begin{lrbox}{\inodeInsertStates}
\begin{minipage}[t]{144pt}
\begin{lstlisting}[language=figure-gyres-dsl,numbers=none,xleftmargin=0pt]
#[module(layer = inode,
         rely = [types])]
pub mod inode {
  #[concrete_state]
  pub struct Directory {
    entries: Vec<DirEntry>,
  }
  struct DirEntry {
    name: Name,
    inode: Box<Inode>,
  }
  #[abstract_state]
  pub mod model {
    pub type Directory =
      Map<Name, Inode>;
  }
  /// `c.entries` and `a` contain
  /// the exact same `(name, inode)`
  /// pairs, with unique names.
  #[equiv]
  pub fn dir_equiv(c: &Directory,
    a: model::Directory) -> bool;
}
\end{lstlisting}
\end{minipage}
\end{lrbox}
\begin{lrbox}{\inodeInsertSpec}
\begin{minipage}[t]{172pt}
\begin{lstlisting}[language=figure-gyres-dsl,numbers=none,xleftmargin=0pt]
#[module(layer = interface,
         rely = [inode, types])]
pub mod verofs {
  /// 1. Root exists and is a directory.
  /// 2. Each dir has a unique root path.
  /// 3. Dirs respect their entry limit.
  #[invariant]
  pub fn valid_fs_tree(fs: &VeroFs)
    -> bool;

  impl VeroFs {
    /// @pre [`valid_fs_tree`];
    ///   valid `parent` and `name`.
    /// @post Preserves [`valid_fs_tree`].
    /// - Ok: Add empty [`Inode`] of `kind`
    ///   at `parent/name`; keep others.
    /// - Err: Leave state unchanged.
    #[op]
    pub fn insert(&mut self, parent: &Path,
      name: &Name, kind: NodeKind)
      -> Result<()>;
  }
}
\end{lstlisting}
\end{minipage}
\end{lrbox}
\begin{lrbox}{\inodeInsertVerus}
\begin{minipage}[t]{206pt}
\begin{lstlisting}[language=figure-verus]
pub fn insert(&mut self, parent: &Path,
  name: &Name, kind: NodeKind) -> (res: Result<()>)
  requires
    valid_fs_tree(old(self)),
    valid_path(parent@), valid_name(name@),
  ensures
    valid_fs_tree(final(self)),
    match res {
      Ok(()) => inserted(old(self)@, final(self)@,
                  parent@, name@, kind),
      Err(_) => final(self)@ == old(self)@,
    },
{
  // Proof steps omitted for brevity.
  let dir = locate_dir(&mut self.root, parent)?;
  if dir.contains(name) {
    return Err(Error::Exists);
  }
  if dir.len() >= self.dir_limit {
    return Err(Error::DirFull);
  }
  dir.put(name.clone(), Inode::new(kind));
  Ok(())
}
\end{lstlisting}
\end{minipage}
\end{lrbox}
\setlength{\inodeInsertPanelHeight}{\dimexpr\ht\inodeInsertStates+\dp\inodeInsertStates\relax}
\ifdim\dimexpr\ht\inodeInsertSpec+\dp\inodeInsertSpec\relax>\inodeInsertPanelHeight
  \setlength{\inodeInsertPanelHeight}{\dimexpr\ht\inodeInsertSpec+\dp\inodeInsertSpec\relax}
\fi
\ifdim\dimexpr\ht\inodeInsertVerus+\dp\inodeInsertVerus\relax>\inodeInsertPanelHeight
  \setlength{\inodeInsertPanelHeight}{\dimexpr\ht\inodeInsertVerus+\dp\inodeInsertVerus\relax}
\fi
\begin{adjustbox}{width=\textwidth,minipage=534pt}
\noindent
\begin{minipage}[t][\inodeInsertPanelHeight][t]{144pt}\usebox{\inodeInsertStates}\end{minipage}\hfill
\begin{minipage}[t][\inodeInsertPanelHeight][t]{172pt}\usebox{\inodeInsertSpec}\end{minipage}\hfill
\begin{minipage}[t][\inodeInsertPanelHeight][t]{206pt}\usebox{\inodeInsertVerus}\end{minipage}\par
\vspace{2pt}
\noindent
\makebox[144pt]{\small\textbf{(a)} DSL: states and equivalence}\hfill
\makebox[172pt]{\small\textbf{(b)} DSL: invariant and \codeword{insert} operation}\hfill
\makebox[206pt]{\small\textbf{(c)} Generated Verus specification and Rust code}\par
\end{adjustbox}\par
  \captionsetup{skip=3pt}
  \captionsetup{belowskip=-10pt}
\caption{\textbf{Specifying and compiling the file-system \codeword{insert} operation in \framework (simplified for clarity).}}
\label{fig:inode-insert}
\end{figure*}

\section{The \framework Framework}
\label{sec:design}

\subsection{Specification DSL: Shared Semantics}
\label{sec:system-model}

\framework provides a typed specification DSL embedded in Rust for generating both concrete implementations and formal specifications.
It unifies statically checked structural declarations with declarative, symbol-bound semantic clauses (\autoref{tab:dsl-constructs}).
By embedding directly into Rust's syntax and type system, the DSL lets a static front-end type-check declarations, resolve symbol references, and enforce module boundaries before synthesis begins.
The \framework runtime then compiles each checked module through LLM-guided lowering and Verus verification into executable Rust implementations with Verus specifications and proofs.

To connect code and proof within each module, the DSL is organized around \emph{states}:
concrete states for the runtime implementation and abstract states for formal verification.
An \emph{equivalence predicate} defines the abstraction relation between these states.
\autoref{fig:inode-insert}(a) gives an example of these two representations for a directory inode.
The concrete state stores a vector of entries, each pairing a name with a child inode, while the abstract state maps names to child inodes.
The equivalence predicate \codeword{dir\_equiv} requires both representations to contain the same name-to-inode pairs with unique names.

\begin{table}[t]
  \centering
  \footnotesize
  \newcommand{\constructcode}[1]{{\scriptsize\fontencoding{T1}\fontfamily{zi4}\selectfont #1}}
  \setlength{\tabcolsep}{4pt}
  \begin{tabularx}{\columnwidth}{@{}l>{\raggedright\arraybackslash}X@{}}
    \toprule
    \textbf{Construct} & \textbf{Description} \\
    \midrule
    \multicolumn{2}{@{}l}{\emph{Module semantics (\autoref{sec:system-model})}} \\
    \addlinespace[1.5pt]
    \constructcode{\#[concrete\_state]} & Runtime data structures for implementation \\
    \constructcode{\#[abstract\_state]} & Logical state and observers for verification \\
    \constructcode{\#[equiv]} & Direct abstraction or set-based predicates \\
    \constructcode{\#[op] @pre, @post} & Operation pre-conditions and post-conditions \\
    \constructcode{\phantom{\#[op] }@algorithm} & Optional private implementation algorithm \\
    \constructcode{\#[invariant]} & State well-formedness property across calls \\
    \midrule
    \multicolumn{2}{@{}l}{\emph{Module composition (\autoref{sec:composition})}} \\
    \addlinespace[1.5pt]
    \constructcode{\#[module(layer, rely)]} & Module boundary, layer, and rely dependencies \\
    \constructcode{\#[opaque], \#[internal]} & Opaque abstract types; module-private items \\
    \constructcode{\#[assumption(allow\_in)]} & External trusted premise and permitted modules \\
    \constructcode{\#[theorem(depends)]} & End-to-end theorem over module guarantees \\
    \bottomrule
  \end{tabularx}
  \captionsetup{skip=1pt}
  \captionsetup{belowskip=-10pt}
  \caption{\textbf{Constructs in the \framework specification DSL.}}
  \label{tab:dsl-constructs}
\end{table}

Over these states, we specify how operations behave.
Following \spec~\cite{liu2026sysspec}, we use Hoare-style pre-conditions and post-conditions to specify operation behavior, and system algorithms to guide implementation generation.
\autoref{fig:inode-insert}(b) presents the DSL description of file-system insertion, which resolves the parent path and adds a new inode to the directory.

To keep generating large systems manageable for LLMs, the DSL follows a divide-and-conquer approach.
It divides a system into small modules and guides the generation of an implementation and formal specification for each module.
Across these modules, the DSL combines rely-guarantee interfaces with module layering to specify dependencies and support composable proofs (\autoref{sec:composition}).

\myparagraph{States.}
Each module declares both the concrete state of its implementation data structures and the abstract state used for verification.
The concrete state fixes the runtime layout used by the module, while the choice of abstract state depends on the properties we aim to prove.
For example, if we only want to prove name uniqueness, we can represent a directory as a sequence of names and require that no name appears more than once.
However, this representation omits the child inodes associated with those names.
To prove that inserting a new name preserves existing children, we instead model the directory as a map from names to child inodes.

\myparagraph{Equivalence predicates.}
After choosing the concrete and abstract states, we define equivalence predicates (\codeword{\#[equiv]}) to specify the abstraction relation connecting a concrete state, or a lower layer's abstract state, to the module's abstract state.
In the direct case, each well-formed concrete or lower-layer state corresponds to a single abstract state, as \codeword{dir\_equiv} specifies in \autoref{fig:inode-insert}(a).
When execution or failure semantics introduce nondeterminism, however, such a state can yield multiple outcomes rather than mapping to one fixed abstract state.
In such cases, the DSL generalizes \codeword{\#[equiv]} to a set-based predicate~\cite{10.1006/inco.1996.0060,10.1145/1040305.1040326}, requiring every possible outcome of that state to be valid and correspond to an abstract state in a permitted set.
For example, when an interrupted update may recover to either the pre-operation or post-operation state, the predicate requires every possible recovery outcome to match one of those two states.
We describe how \sys lifts these predicates across layers for crash refinement in \autoref{sec:crash-safety}.

\myparagraph{Functional specifications.}
Once the states are defined, developers attach pre-conditions (\codeword{@pre}) and post-conditions (\codeword{@post}) to operation declarations to specify how each operation acts on them.
Pre-conditions define the assumptions under which an operation may be called,
while post-conditions relate its resulting state and return value to its initial state, including expected error cases.
These conditions guide both implementation generation and proof development.
For code generation, \framework uses them to produce an implementation with the specified behavior.
For verification, it compiles them into Verus \codeword{requires} and \codeword{ensures} clauses over the abstract state so that Verus checks both the specified transition and preservation of the equivalence predicate.
The runtime then uses verifier feedback to revise the implementation and proof until verification succeeds.

The \codeword{insert} operation in \autoref{fig:inode-insert}(b) uses its pre-condition to require valid input arguments and its post-condition to specify the resulting file-system state for both success and failure.
These clauses guide the generated Rust implementation and its Verus specification in \autoref{fig:inode-insert}(c).
When verifying stronger properties such as crash safety, post-conditions also specify how each operation updates durability and permitted recovery outcomes (\autoref{sec:crash-safety}).

Pre-conditions and post-conditions alone may leave complex multi-step operations underspecified for code generation.
The DSL therefore supports optional \emph{system algorithms} (\codeword{@algorithm}) that let developers specify concrete implementation steps to improve performance, make verification easier, or enforce a specific execution order.
For example, an algorithm can require flushing a write-ahead log before publishing its commit marker (\autoref{sec:crash-safety}).
Because these algorithms stay private, callers' proofs rely only on the operation's pre-conditions and post-conditions, while developers can refine internal execution without changing the module's interface.

\myparagraph{Invariants.}
Developers can also declare named state invariants (\codeword{\#[invariant]}) to specify well-formedness properties at operation boundaries.
These invariants guide implementation generation by constraining the generated code and compile into Verus predicates for verification.
Constructors produce states satisfying these predicates, and operations assume the relevant invariants in their pre-conditions and preserve them in their post-conditions.
Unlike Verus loop invariants, they describe module-level properties that operations must preserve across calls.
When an invariant check fails, verification feedback directly guides revisions to function implementations until the property holds.
For example, \codeword{valid\_fs\_tree} in \autoref{fig:inode-insert}(b) specifies the tree properties that public file-system operations must preserve.

\subsection{Specification DSL: Module Composition}
\label{sec:composition}

Although the DSL describes both implementations and formal specifications, generating and verifying a complete file system in a single task becomes difficult as the number of operations and their interactions grows.
We therefore divide the system into separate modules and compose their implementations and proofs through specified interfaces.
This allows \framework to construct a verified file system from modules that can be generated and proved separately.

\myparagraph{Module composition.}
We adapt rely-guarantee reasoning from \spec~\cite{liu2026sysspec} and extend it so that a single module interface composes both implementation code and formal proofs.
The DSL expresses these interfaces through typed module declarations (\codeword{\#[module]}).
A module's public declarations automatically form its \emph{guarantees}: they expose the operations that callers invoke, together with the abstract states, invariants, and pre-conditions and post-conditions that callers' proofs use.
Each module lists its allowed dependencies in a \codeword{rely} attribute and may reference only items exposed by those modules.
Because callers import callee guarantees directly, code dependencies and proof assumptions stay aligned.

For example, the file system's \codeword{insert} operation uses the inode module's state representations and relies on its \codeword{lookup} and \codeword{new} operations.
To verify \codeword{insert}, the proof composes those operations' guarantees with the inode well-formedness invariant to show that \codeword{insert} satisfies its specification.
In turn, \codeword{insert} exposes its own interface and guarantees that the resulting file-system state satisfies its post-conditions.

When \framework compiles these modules to Verus, rely-guarantee interfaces carry this proof composition directly into verification.
At each cross-module call, Verus checks that the caller satisfies the callee's pre-conditions and makes the callee's proved post-conditions available to the caller's proof without inspecting the callee's implementation.
Formal proofs thus confirm that composed implementations respect the same rely-guarantee interfaces that guided code generation.

\myparagraph{Layer abstraction.}
During code generation, rely-guarantee interfaces specify which types and operations a module may use.
During verification, Verus incorporates the properties exposed by these interfaces into the caller's proof conditions and submits them to the SMT solver.
The abstraction level of these interfaces determines how much detail the solver must reason about and directly affects verification difficulty.
To prove \codeword{insert} correct, for example, we can use inode interfaces while abstracting away the on-disk format.
If the dependencies instead require reasoning directly about physical disk blocks, verification can consume excessive solver resources or fail to complete.

\begin{figure}[t]
  \centering
  \includegraphics[width=\columnwidth]{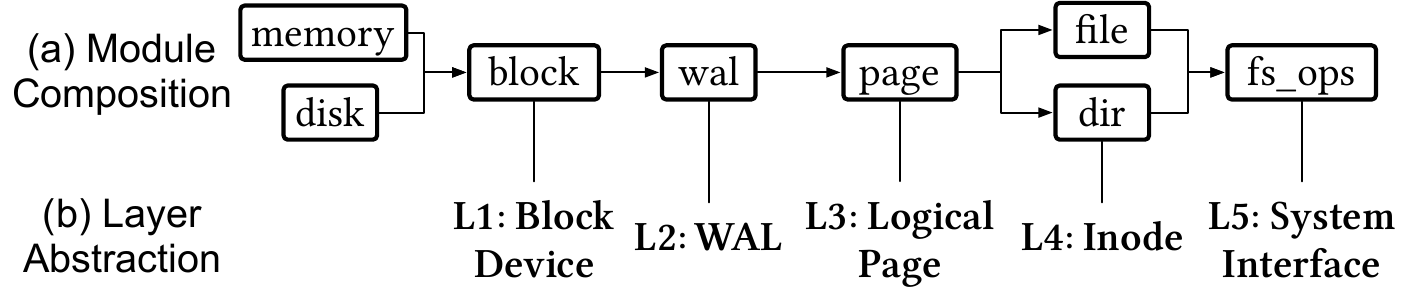}
  \captionsetup{skip=3pt}
  \captionsetup{belowskip=-10pt}
  \caption{\textbf{Module composition and layer abstraction in \sys (simplified for clarity).}}
  \label{fig:layers}
\end{figure}

To address this issue, the DSL introduces \emph{layer abstraction}, grouping modules by abstraction level: a module at layer~$k$ may rely only on modules at layer~$k$ or lower, with no cyclic dependencies (\autoref{fig:layers}).
For example, the interface layer operates on inodes and obtains its guarantees from the inode layer instead of depending directly on the device layer.

To keep lower-layer details out of upper-layer proofs, the DSL also provides two visibility attributes.
An \codeword{\#[opaque]} abstract state type remains visible to callers, but hides its underlying representation so they reason about it only through public observers and operations.
By contrast, \codeword{\#[internal]} keeps an entire definition, such as a module-private helper or representation predicate, out of the module's guarantees so other modules cannot reference it at all.

\myparagraph{External assumptions.}
A verified system still depends on external hardware or host components outside the proof scope, such as atomic single-block writes or host file I/O.
The DSL declares these trusted premises explicitly with \codeword{\#[assumption]}, specifying both the assumed behavior and the modules permitted to use it.
This makes the trusted computing base explicit at the specification level and restricts where external assumptions may enter proofs.

\myparagraph{Correctness theorem.}
Rely-guarantee interfaces and layer abstraction verify individual operations, while whole-system correctness requires an end-to-end guarantee over complete executions.
The DSL uses \codeword{\#[theorem]} to declare a system-level property together with the modules whose proved guarantees it combines.
Once those modules pass verification, \framework compiles each theorem into Verus \codeword{proof} functions to check the composed system as a whole.
For example, a functional correctness theorem can require that every operation in any finite execution preserves inode-tree well-formedness, satisfies its specification, and keeps file and directory contents consistent with storage.
As the system evolves, developers can extend this theorem to stronger properties such as crash safety.

\myparagraph{Design guidelines.}
Choosing suitable state abstractions and module layers remains the developer's responsibility, since these choices define the system's architecture and target properties.
The DSL structures this effort around three guidelines: model only the abstract state needed for the target property, partition state across small modules to keep invariants and proofs local, and stack modules into layers to hide low-level layouts from callers.
Developers can start from a minimal design and refine it iteratively using verifier feedback (\autoref{sec:verification-runtime}).

\subsection{Compilation and Verification Runtime}
\label{sec:verification-runtime}

The \framework runtime builds deterministic checks around a specification intermediate representation (Spec IR) to compile and evolve verified Rust and Verus code.

\myparagraph{Development workflow.}
Before invoking an LLM, a static front-end parses these specifications into the Spec IR to type-check declarations and resolve symbol links.
It also validates layering, acyclic dependencies, visibility rules, and assumption scopes so structural errors fail early.
The runtime then compiles the checked IR with an LLM and Verus feedback, reporting failed checks or counterexamples if verification exceeds its budget so the developer can refine the specification.

Once Verus accepts a module, the runtime checks the generated code and proofs against the Spec IR to ensure that signatures match the input specification without violating layering or visibility rules.
It also rejects proof escapes such as \codeword{admit} or \codeword{assume}, along with any undeclared external assumptions.
With these automated checks in place, developer review focuses on confirming that the generated formal specifications match the intended behavior in the DSL.

\myparagraph{Bottom-up compilation.}
To compile a complete system, \framework extracts an acyclic module dependency graph from the Spec IR and processes modules from the bottom up.
Before compiling a module, the runtime slices the input to the public interfaces of its direct \codeword{rely} dependencies and strips out their \codeword{\#[internal]} items, \codeword{\#[opaque]} representations, and algorithms.
This isolation keeps lower-layer details out of the LLM input so generation respects layer abstraction.

Within each module, the runtime co-generates the Rust implementation with Verus specifications and proofs, revising them from Verus diagnostics until verification succeeds while preserving the DSL behavior.
Once a module passes Verus and post-verification checks, dependent modules can rely on its proved guarantees.
If an upper-layer proof finds a dependency's guarantees too weak or incomplete, the runtime can revisit that lower module to strengthen them without violating the DSL constraints and re-verify affected modules upward in bottom-up order.
After all modules referenced by a \codeword{\#[theorem]} pass, \framework compiles and checks the corresponding Verus \codeword{proof} functions to confirm that the composed system meets its end-to-end properties.

\myparagraph{Incremental evolution.}
The same pipeline handles specification updates for stronger properties, new features, or optimizations.
After the developer updates the specification in the DSL, the runtime diffs the old and new Spec IRs to classify the scope of each change.
Edits confined to a module's implementation algorithm or private representation trigger recompilation of that module alone, whereas changes to public interfaces or shared abstract states propagate upward along the dependency graph.
Unaffected modules remain frozen and reuse their existing verified code and proofs, while affected modules recompile from the bottom up.
Finally, \framework re-checks the updated correctness theorems so that the evolved system meets its new guarantees without breaking earlier properties that still apply.

\myparagraph{Implementation.}
We implement the DSL as a standalone 5.2K-line Rust crate (developed with LLM-agent~\cite{openai-codex} assistance) using attribute macros and abstract type stubs, reusing \codeword{rustc} and \codeword{rustdoc} to check types and symbol links statically.
Because specifications compile independently, generated code carries no dependency on this crate, leaving the trusted computing base unchanged.
The Rust runtime parses both input specifications and generated Rust and Verus modules to build and diff the Spec IR, enforce post-verification checks, and drive the LLM and Verus.

\section{The \sys File System}
\label{sec:generation}

\subsection{System Overview}

\sys is a single-threaded, crash-safe userspace file system implemented in Rust, generated by \framework from specifications in its DSL and exposed to Linux applications through a FUSE adapter.
We develop \sys incrementally to mirror how real storage systems grow.
We first generate an in-memory core verified for functional correctness.
We then evolve \sys in two stages.
First, we add persistent storage and a write-ahead log for crash safety, then extend the log with group commit.
Second, we apply targeted optimizations for better performance and new features to support a wider range of applications.

\myparagraph{System complexity.}
\sys is implemented in Rust and verified with Verus.
The verified core consists of 4.5K lines of Rust implementation code, 6.0K lines of Verus specifications, and 13.4K lines of Verus proofs, generated from 2.6K lines of specifications in the DSL.

\myparagraph{Trusted computing base.}
The correctness of \sys relies on the VFS and the FUSE adapter to correctly translate Linux file-system requests into calls to the verified core's interface.
The Rust toolchain and the Verus verifier are also part of the trusted computing base, as they compile the verified code and check its proofs, respectively.

\subsection{Architecture and Functional Correctness}
\label{sec:functional-correctness}

\myparagraph{Layered architecture.}
Following \framework's layer abstraction, \sys organizes its fifteen modules into five layers (\autoref{fig:layers}), where each layer exposes an abstract state and hides lower-level representations so upper-layer proofs stay tractable.
Layer~1 (Block Device) abstracts storage behind a Rust trait for 4\,KB block reads, writes, and \codeword{sync}.
The initial core uses an in-memory backend, and the trait lets later evolutions introduce persistent storage without changing upper layers.
Layer~2 (WAL) turns block writes into atomic multi-block transactions so upper layers do not need to reason about logging or recovery.
The initial core omits this layer and runs directly over Layer~1 until crash-safety evolution (\autoref{sec:crash-safety}).
Layer~3 (Logical Page) groups logical pages into \codeword{object} abstractions and maps them internally to physical blocks, hiding physical block mappings and storage locations from upper layers.
Layer~4 (Inode) builds files and directories on top of logical pages, exposing each inode's metadata, file byte sequences, and single-directory name-to-inode tables while hiding page and entry layouts.
Layer~5 (System Interface) implements POSIX-like file and directory operations over Layer~4, resolves paths through the directory tree, and hosts the system's end-to-end correctness theorems.

\myparagraph{Composing multi-step operations.}
To generate the in-memory core, the system interface layer specifies each operation over the inode layer's logical inode image and requires every call to preserve the global \codeword{valid\_fs\_tree} invariant (\autoref{fig:inode-insert}).
We take \codeword{rename} as a representative example of a multi-step operation that chains \codeword{unlink}, \codeword{destroy}, and \codeword{link} calls.
Its intermediate states temporarily violate \codeword{valid\_fs\_tree}: removing an overwritten target leaves a dangling reference, and unlinking the source detaches a subtree until the final \codeword{link} completes.
The inode layer's guarantees therefore specify transitions over a flat logical inode image without assuming a valid directory tree.
Each post-condition states both its update and what stays unchanged: \codeword{link} and \codeword{unlink} modify only the target parent directory, while \codeword{destroy} removes only the deleted inode and leaves all other inodes intact.
Guided by these guarantees, \framework co-generates \codeword{rename}'s code and proof, chaining the intermediate inode images to restore \codeword{valid\_fs\_tree} without unfolding lower-layer page mappings or entry layouts.

\myparagraph{Functional correctness theorem.}
Composing all verified operations at the system interface layer, the functional correctness theorem proves that across any finite sequence of calls from a valid initial state, every call preserves \codeword{valid\_fs\_tree} at its boundary and matches the return value, error, and logical state transition specified in the DSL.

\subsection{Crash-Safety Evolution}
\label{sec:crash-safety}

Starting from the functionally correct in-memory core, we evolve \sys to prove crash safety through layered crash refinement, following Yggdrasil~\cite{sigurbjarnarson2016yggdrasil}.

\myparagraph{Asynchronous block device state.}
To model crashes over persistent storage, we assume atomic 4\,KB block writes and ordered \codeword{sync} barriers and generalize the block device layer's abstract state to $S = (\mathit{Cache}, \mathit{Durable}, \mathit{Pending})$.
Here $\mathit{Cache}$ is the readable image, $\mathit{Durable}$ is the flushed image, and $\mathit{Pending}[a]$ holds the complete blocks that may persist at address~$a$.
A \codeword{write} updates $\mathit{Cache}$ and adds the new block to $\mathit{Pending}$ (a failed write may still leave the new block pending), while \codeword{sync} sets $\mathit{Durable}$ to $\mathit{Cache}$ and narrows each $\mathit{Pending}[a]$ to $\{\mathit{Cache}[a]\}$.
A crash discards volatile memory and $\mathit{Cache}$, picks any image $I$ with $I[a] \in \mathit{Pending}[a]$ independently per block, and enters $(I, I, a \mapsto \{I[a]\})$; hence crash-visible state changes only at block-device calls.

\myparagraph{WAL and persistent ordering.}
Above the block device, we add the WAL layer to turn multi-block updates into atomic transactions.
To capture mid-operation crashes, \codeword{commit} and \codeword{recover} witness a ghost trace over each block-device call (both \codeword{Ok} and \codeword{Err}) in their post-conditions, with induction proving every prefix remains recoverable under a set-based equivalence predicate.
When developing this layer, we find that this specification leaves \codeword{commit}'s write order open during generation, so a candidate may write the redo log and commit marker before \codeword{sync}, risking an incomplete log on crash.
\framework rejects this candidate at the marker \codeword{write}, even with a trailing \codeword{sync}, because the trace's publish step requires singleton $\mathit{Pending}$ sets for all redo and descriptor blocks (just as replay requires a durable marker).
We then use a system algorithm to constrain the commit sequence, requiring \codeword{sync} to flush the redo log before writing the commit marker so \framework generates and verifies a crash-safe implementation.

\myparagraph{Lifting transactions across layers.}
Layer abstraction keeps upper-layer proofs independent of the WAL, its internal traces, and device state.
At runtime, each call at the system interface layer stages its updates inside a single WAL transaction, discarding them on error and committing them together on success.
For verification, each layer lifts the set-based equivalence predicate from block images at Layer~2 to logical pages at Layer~3 and logical inode images at Layers~4 and~5.
Because all updates of a call commit in one transaction, the system interface layer proves that recovery yields either the original or the complete updated inode image without unfolding physical block mappings or pending device writes.

\myparagraph{Group commit.}
To avoid synchronous I/O on every update, we next evolve the WAL layer to buffer completed transactions across calls and serve subsequent reads from memory.
When the caller invokes \codeword{sync} or a new transaction would exceed the WAL's deduplicated block capacity, the WAL layer flushes the accumulated batch through the same commit protocol.
Because its transactional interface remains unchanged, upper-layer functional proofs carry over untouched while only the top-level durability guarantee adapts to batched commits.

\begin{table}[t]
  \centering
  \small
  \newcommand{\headerDelta}{{\usefont{OT1}{cmr}{bx}{n}\symbol{1}}}
  \resizebox{\columnwidth}{!}{%
    \begin{tabularx}{1.24\columnwidth}{@{}l@{\hspace{3pt}}>{\raggedright\arraybackslash}X@{\hspace{3pt}}r@{\hspace{2pt}}r@{\hspace{2pt}}r@{\hspace{2pt}}r@{}}
      \toprule
      \textbf{Change} & \textbf{Description} & \textbf{\headerDelta\kern0.5pt DSL} &
      \textbf{\headerDelta\kern0.5pt C+S (\texttimes\headerDelta DSL)} &
      \textbf{\headerDelta\kern0.5pt P} & \textbf{\headerDelta\kern0.5pt M} \\
      \midrule
      Crash safety & Add persistent storage and a WAL for crash recovery. & 1,014 & 3,602 (3.6$\times$) & 4,145 & 9 \\
      Group commit & Buffer transactions and batch WAL flushes across calls. & 87 & 753 (8.7$\times$) & 936 & 3 \\
      Zero mappings & Skip decoding all-zero page-mapping blocks. & 3 & 6 (2.0$\times$) & 33 & 1 \\
      Inode cursor & Track where to resume free-inode allocation scans. & 9 & 112 (12.4$\times$) & 97 & 1 \\
      Directory cache & Cache indexed directory snapshots for fast lookups. & 57 & 306 (5.4$\times$) & 130 & 1 \\
      Extents & Replace flat page maps with on-demand extent leaves. & 122 & 997 (8.2$\times$) & 1,550 & 3 \\
      POSIX metadata & Persist inode attributes and add atomic \codeword{setattrs}. & 299 & 951 (3.2$\times$) & 807 & 6 \\
      \bottomrule
    \end{tabularx}%
  }
  \captionsetup{skip=6pt}
  \captionsetup{belowskip=-10pt}
  \caption{\textbf{Evolution of \sys from the in-memory core.}
  DSL, C+S, and P denote specifications written in the \framework DSL, generated Rust code and Verus specifications (with ratios to $\Delta$\,DSL), and Verus proofs, respectively, with $\Delta$ counting added and deleted lines relative to the previous stage.
  $\Delta$\,M reports the number of modified DSL modules.}
  \label{tab:eval-evolution-features}
\end{table}

\myparagraph{Crash-safety correctness theorem.}
We evolve the correctness theorem from \autoref{sec:functional-correctness} in two stages.
With synchronous commits, we prove end-to-end crash refinement over any finite execution interleaving completed calls, mid-operation commit prefixes, crashes, and finite recovery traces:
every reachable state refines a set of permitted healthy states from an abstract atomic execution, every returned update survives crashes, and recovery tolerates repeated crashes across replay and header-clear steps to restore a healthy file system once uninterrupted.
With group commit, we adapt this guarantee to prefix crash consistency, proving that recovery yields a healthy state matching a prefix of completed updates and that every successful \codeword{sync} makes all preceding updates durable.

\subsection{Performance and Feature Evolution}

After proving crash safety, we apply the remaining five evolutions in \autoref{tab:eval-evolution-features} to improve runtime performance and POSIX compatibility.
Three optimizations, such as caching indexed directory snapshots, refine internal execution without changing a module's abstract state or interface, so \framework regenerates and re-verifies only a single module while reusing all other proofs.
The remaining two evolutions, such as adding persisted POSIX metadata, alter shared representations or public interfaces, so \framework recompiles only the affected modules bottom-up and re-checks the crash-safety theorem while reusing proofs of unchanged layers.

\section{Evaluation}
\label{sec:evaluation}

\subsection{Generation and Evolution}
\label{sec:eval-gen-evol}

\myparagraph{Workflow and models.}
Starting from specifications in the \framework DSL, we first generate an initial in-memory implementation of \sys with 64 functions.
We then evolve \sys to support crash safety by adding a persistent storage backend and a WAL layer, expanding the system to 129 functions.
Finally, we apply six further evolution steps
to reach the final system of 15 modules and 171 functions.

To evaluate \framework across language models with different formal-verification reasoning capabilities~\cite{verus-proof-index}, we run the same specifications and workflow on five models: three stronger models---DeepSeek-V4.1-Flash~\cite{deepseek-v4-1-flash} (DS) on Pi~\cite{pi-coding-agent}, and GPT-6.1-Sol~\cite{gpt-6-1-sol} (Sol) and GPT-6-Astra~\cite{gpt-6-astra} (Astra) on Codex~\cite{openai-codex}, ordered from lower to higher capability---and two weaker models, GLM-5.3-Flash~\cite{glm-5-3-flash} (GLM) and Qwen-3.8-Flash~\cite{qwen-3-8-flash} (Qwen) on Pi.

All verification and evaluation experiments run on a Linux desktop with 12 CPU cores, 16~GiB of RAM and an SSD, using Verus 0.2026.11.02~\cite{verus-2026-11-02} and Rust 1.99.0~\cite{rust-1-99-0}.

\begin{figure}[!t]
  \centering
  \includegraphics[width=0.9\columnwidth]{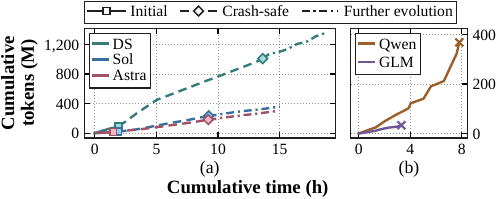}
  \captionsetup{skip=3pt}
  \captionsetup{belowskip=-10pt}
\caption{\textbf{Cumulative cost of the full workflow for stronger models (a) and initial generation for weaker models (b).}
Crosses mark timeouts.}
  \label{fig:eval-generation-cost}
\end{figure}

\myparagraph{Generation correctness.}
As \autoref{fig:eval-generation-cost}(a) shows, all three stronger models complete the entire end-to-end generation and evolution workflow through the final 171-function system.
For each model, Verus verifies every generated module, its invariants, and the system-level correctness theorems.
We also manually review the generated formal specifications and theorem statements to confirm that they faithfully reflect the functional behavior, module invariants, and system-level properties specified in the DSL without weakening or omitting requirements.
Verus checks the entire generated system, including its end-to-end correctness theorems, in under one minute.

By contrast, the two weaker models fail to complete the task: as \autoref{fig:eval-generation-cost}(b) shows, both time out and exit partway through initial generation without producing a complete verified implementation.
Their runs show that these timeouts occur because the models stall when they cannot construct valid proofs or repair verification errors from Verus feedback.
End-to-end verified generation with \framework therefore currently requires models with strong formal-reasoning capabilities.

\myparagraph{Development effort.}
With \framework, one PhD student built and evolved \sys in about three weeks, including writing and updating the DSL specifications, running generation and verification, and reviewing the generated formal specifications.
By contrast, the manually verified systems in \autoref{tab:motiv-verification-patterns} take months to multiple person-years (e.g., roughly 18 months by a team for FSCQ).
In lines of code, 2.6K lines in the DSL produce 23.9K lines of verified Rust and Verus code (about 9$\times$), automating all 13.4K lines of proofs.

\subsection{Method Comparison}
\label{sec:eval-comparison}

\myparagraph{Baseline workflows.}
To evaluate \framework's co-generation from its DSL, we compare it against two baseline workflows across two representative phases from \autoref{sec:eval-gen-evol}.
\emph{Phase~I} represents initial generation by building the in-memory core for functional correctness, whereas \emph{Phase~II} represents system evolution by extending it to crash safety, the broadest change in evolution.
The first baseline (\emph{Two-stage}) follows the decoupled workflow in \autoref{fig:approach-comparison}~(II):
it first generates an executable Rust implementation from the specification in the DSL without proofs, and then runs KVerus~\cite{liu2026kverus}, a state-of-the-art Verus proof-automation harness, to construct Verus specifications and proofs for that code.
The second baseline (\emph{Functional}) omits the DSL's abstract states and layer abstractions while keeping co-generation and the same operational and system-level correctness targets, modeling purely functional specification workflows such as \spec~\cite{liu2026sysspec} under a stronger verification-enabled setting.

\begin{table}[t]
  \centering
  \small
  \setlength{\tabcolsep}{1.5pt}
  \begin{adjustbox}{max width=\columnwidth}
    \begin{tabular}{@{}l*{12}{c}@{}}
      \toprule
      \multirow{3}{*}{\textbf{Workflow}} & \multicolumn{3}{c}{\textbf{Total tokens (M)}} & \multicolumn{9}{c}{\textbf{Correctness}} \\
      \cmidrule(lr){2-4}\cmidrule(lr){5-13}
       & \multirow{2}{*}{\textbf{DS}} & \multirow{2}{*}{\textbf{Sol}} & \multirow{2}{*}{\textbf{Astra}}
       & \multicolumn{3}{c}{\textbf{DS}} & \multicolumn{3}{c}{\textbf{Sol}} & \multicolumn{3}{c}{\textbf{Astra}} \\
      \cmidrule(lr){5-7}\cmidrule(lr){8-10}\cmidrule(lr){11-13}
       & & & & \textbf{Func} & \textbf{Inv} & \textbf{Thm} & \textbf{Func} & \textbf{Inv} & \textbf{Thm} & \textbf{Func} & \textbf{Inv} & \textbf{Thm} \\
      \midrule
      \multicolumn{13}{@{}l}{\textit{\textbf{Phase~I:} Initial generation (functional correctness)}} \\
      \textbf{Functional} & 153.0 & 17.9 & 16.3 & 59/64 & 3/5 & 0/1 & 63/64 & 4/5 & 0/1 & 63/64 & 4/5 & 0/1 \\
      \textbf{Two-stage} & 232.6 & 52.8 & 20.1 & 62/64 & 4/5 & 0/1 & 63/64 & 4/5 & 0/1 & 64/64 & 5/5 & 1/1 \\
      \textbf{\framework} & 94.2 & 21.1 & 17.1 & 64/64 & 5/5 & 1/1 & 64/64 & 5/5 & 1/1 & 64/64 & 5/5 & 1/1 \\
      \midrule
      \multicolumn{13}{@{}l}{\textit{\textbf{Phase~II:} System evolution (crash safety)}} \\
      \textbf{Functional} & 142.6 & 89.2 & 92.8 & 80/129 & 5/14 & 0/4 & 115/129 & 7/14 & 0/4 & 119/129 & 7/14 & 0/4 \\
      \textbf{Two-stage} & 4832.0 & 373.0 & 448.1 & 87/129 & 5/14 & 0/4 & 118/129 & 7/14 & 0/4 & 121/129 & 9/14 & 2/4 \\
      \textbf{\framework} & 912.6 & 211.9 & 165.6 & 129/129 & 14/14 & 4/4 & 129/129 & 14/14 & 4/4 & 129/129 & 14/14 & 4/4 \\
      \bottomrule
    \end{tabular}
  \end{adjustbox}
  \captionsetup{belowskip=-10pt}
  \captionsetup{skip=2pt}
  \caption{\textbf{Workflow comparison across two phases.}
  DS, Sol, and Astra denote DeepSeek-V4.1-Flash, GPT-6.1-Sol, and GPT-6-Astra.
  Func, Inv, and Thm report verified functions, module invariants, and system-level theorems out of each phase total.}
  \label{tab:workflow-comparison}
\end{table}

\myparagraph{Comparison results.}
\autoref{tab:workflow-comparison} summarizes the comparison results.
We check each generated implementation with Verus and manual review to verify whether (i) each function behaves as specified, (ii) each module preserves its invariants, and (iii) the composed system satisfies the correctness theorems without omissions.
\framework is the only workflow that achieves complete verification across both phases and all three models, while using 43\%--81\% fewer tokens than Two-stage in Phase~II.
In Phase~I, both baselines verify most individual functions locally, and GPT-6-Astra proves the system-level theorem under Two-stage.
When evolving to cross-layer crash safety in Phase~II, however, both baselines break down, whereas \framework completes full verification on every model.

\myparagraph{Design ablation and root-cause analysis.}
Inspecting the baseline runs reveals how three core mechanisms in \framework drive both verification completeness and cost savings.
First, comparing Functional with \framework evaluates the impact of explicit proof requirements such as abstract states: without them, even a co-generation agent cannot reliably infer the required logical states and module invariants, failing every system-level theorem across all models.
Second, comparing Two-stage with \framework highlights the impact of co-generation: generating code before verification locks in implementation choices that are neither tuned for proving nor cleanly isolated across layers, forcing costly rewrites during verification and inflating proof complexity.
On DS in Phase~II, for example, because proving starts from code that leaves storage internals exposed, Two-stage lets physical-block details leak into upper-layer inode proofs instead of reasoning over logical pages, requiring 4.2$\times$ the verification time and over 2$\times$ the solver resource count while still failing to verify the full system.
Third, during evolution, \framework limits code regeneration and proof updates to affected modules while reusing unchanged verified layers, avoiding system-wide rework and substantially reducing both token consumption and verification overhead.

\subsection{Real-World Applications}
\label{sec:eval-apps}

To evaluate whether \sys is correct and usable in practice, we run file-system test suites and real-world applications on the generated implementation.
On \codeword{xfstests}~\cite{xfstests}, a widely used suite for file-system functionality, \sys fails 36 out of 809 tests, all because of unsupported features such as hard links, symbolic links, and files that exceed its maximum file size.
On \codeword{pjdfstest}~\cite{pjdfstest}, which checks POSIX compliance, \sys fails 53 out of 238 tests, all due to unimplemented features.
Evolving \sys with POSIX metadata (\autoref{tab:eval-evolution-features}) lets it pass 49 additional tests, showing that \framework lets developers incrementally broaden POSIX compatibility while preserving end-to-end verification.
To test crash safety and recovery, we also run CrashMonkey~\cite{222585}, which finds no bugs across all supported one- and two-operation tests.
Finally, we run \codeword{git}, \codeword{make}, and \codeword{gcc} on \sys and confirm that each application completes and produces the expected outputs.

\subsection{Runtime Performance}
\label{sec:eval-perf}

\begin{figure}[t]
  \centering
  \includegraphics[width=\columnwidth]{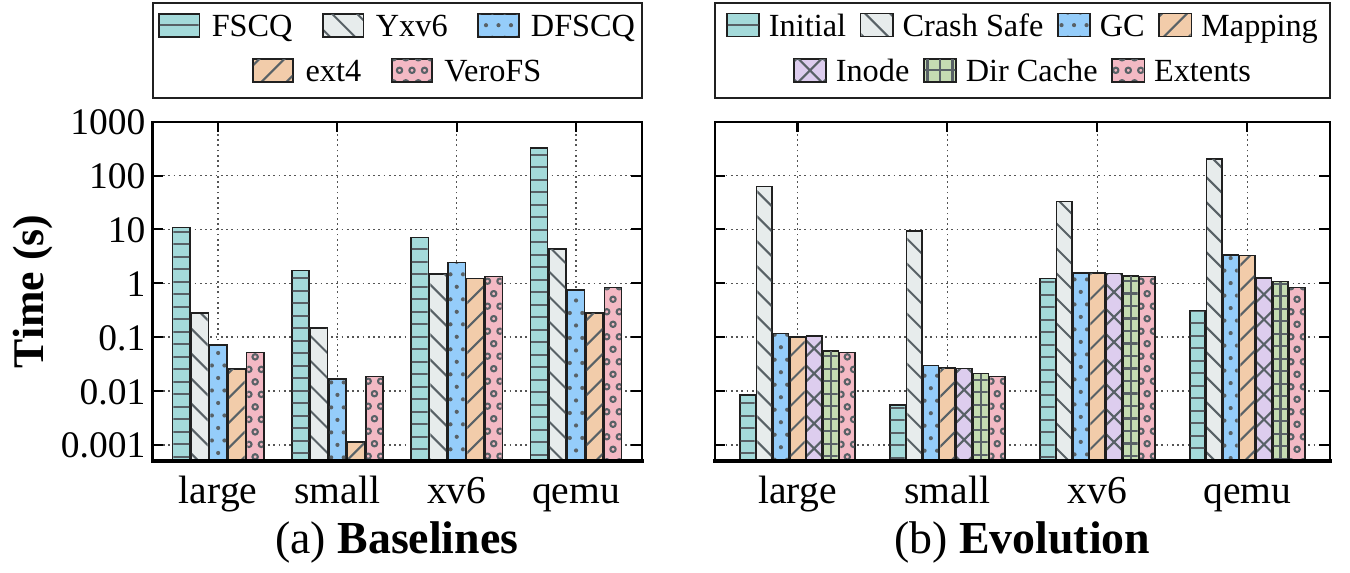}
  \captionsetup{belowskip=-10pt}
  \captionsetup{skip=1pt}
  \caption{\textbf{Runtime performance of \sys against baseline file systems (a) and across evolution stages (b).}
  \codeword{large} and \codeword{small} run mixed read and write operations on large and small files, \codeword{xv6} compiles xv6~\cite{mit-xv6}, and \codeword{qemu} copies QEMU~\cite{qemu} files.
  Lower is better.
  The y-axis uses a log scale.}
  \label{fig:runtime-performance}
\end{figure}

\begin{table*}[t]
  \centering
  \footnotesize
  \setlength{\tabcolsep}{4pt}
  \begin{tabularx}{\textwidth}{@{}ll>{\raggedright\arraybackslash}Xrrr@{}}
    \toprule
    \textbf{System (Prior Verifier)} & \textbf{Component} & \textbf{Verified Properties} &
    \textbf{DSL} & \textbf{C+S (\texttimes DSL)} & \textbf{P} \\
    \midrule
    pKVM~\cite{deacon2020pkvm} (CN~\cite{pulte2023cn}) & Early allocator &
      Returns zeroed contiguous pages within bounds, never re-allocates a page, and leaves other bytes unchanged. &
      85 & 120 (1.4$\times$) & 33 \\
    \addlinespace[2pt]
    ARM64 KVM~\cite{dall2014kvmarm} (RefinedC~\cite{sammler2021refinedc}) & PTE encoding &
      Encodes exact PTE bits, never overwrites valid entries, rejects illegal permissions, and ignores unused bits. &
      82 & 151 (1.8$\times$) & 133 \\
    \addlinespace[2pt]
    Hyperkernel~\cite{nelson2017hyperkernel} (Irpy/Z3~\cite{demoura2008z3}) & FD table &
      Keeps exact FD and file reference counts, shares file offsets across aliases, and clears file slots on last close. &
      149 & 472 (3.2$\times$) & 217 \\
    \addlinespace[2pt]
    NrOS~\cite{bhardwaj2021nros} (Verus~\cite{lattuada2024verus}) & Two-level page table &
      Matches map, unmap, and lookup to a VA-to-PA map, tracks active leaves per root, and keeps mapped physical frames unique. &
      147 & 335 (2.3$\times$) & 274 \\
    \bottomrule
  \end{tabularx}
  \captionsetup{skip=3pt}
  \captionsetup{belowskip=-10pt}
  \caption{\textbf{Generalizability across four OS components.}
  DSL, C+S, and P follow \protect\autoref{tab:eval-evolution-features} as total source lines.}
  \label{tab:eval-generalizability}
\end{table*}

To evaluate the runtime performance of \sys, we measure its execution time across four workloads on an SSD and compare it with four baseline file systems (\autoref{fig:runtime-performance}(a)): the production file system ext4 (\texttt{data=journal,async}) and three verified research file systems, FSCQ~\cite{chen2015fscq}, Yggdrasil (Yxv6)~\cite{sigurbjarnarson2016yggdrasil}, and DFSCQ~\cite{chen2017dfscq}.
We run each workload with a single client thread.
Across all four workloads, \sys outperforms both FSCQ and Yxv6.
Compared with DFSCQ, \sys performs comparably and runs slightly slower on some workloads because DFSCQ implements optimizations such as log-bypass writes.
Compared with ext4, \sys remains slower because it runs in userspace through FUSE and lacks ext4's mature in-kernel optimizations.

Next, we measure \sys across its evolution stages on the same four workloads (\autoref{fig:runtime-performance}(b)).
Moving from the in-memory version to the crash-safe SSD-backed version sharply increases runtime because of synchronous logging and flushing.
Subsequent optimization steps (\autoref{tab:eval-evolution-features}) steadily recover this overhead and improve runtime performance on their targeted workloads.
Overall, these results show that \framework lets developers evolve a verified file system for better performance while preserving crash safety.

\subsection{Generalizability Across OS Components}
\label{sec:eval-generalizability}

To evaluate whether \framework generalizes beyond file systems, we select four sequential OS components originally verified under four distinct frameworks (\autoref{tab:eval-generalizability}).
From each component's target functional properties, we write its specification in the \framework DSL, generate and verify its Rust and Verus implementation end-to-end, and manually review the generated formal specifications against the input specification.
Verus verifies every module and proof with zero errors.
As in \sys, code and formal specifications (C+S) contain 1.4--3.2$\times$ as many lines as \framework's specifications (DSL), while proofs (P) are generated and machine-checked automatically.

Across these components, the DSL expresses varied sequential functional-correctness properties: it layers state refinement across \codeword{rely} modules, checks exact bit-level encoding, preserves global invariants, and proves multi-step properties across calls.
None of the original artifacts involves concurrency; in the two C cases, Rust's borrow types enforce the exclusive pointer ownership previously written in sequential separation logic, while the DSL specifies that unmodified memory stays intact and allocated regions do not overlap.
Because \framework targets safe Rust, it does not support features from the original systems that require unsafe code, such as raw-pointer ownership transfer.

\section{Discussion}
\label{sec:discussion}

\myparagraph{Specification design and review.}
Developers still define intent in the \framework DSL and inspect the generated formal specifications so verifier-guided revisions do not weaken required behavior.
Because Verus checks implementation and proof bodies, \framework blocks proof escapes and undeclared assumptions, and theorem-level composition exposes inconsistent intermediate interfaces, human review focuses primarily on confirming that state models, invariants, external assumptions, and top-level specifications match the DSL.
Future work can further reduce this review effort by formalizing more of the DSL semantics or automating faithfulness checks~\cite{298758}.

\myparagraph{Towards high-performance and concurrent systems.}
\sys currently runs single-threaded in userspace over FUSE and omits optimizations such as log-bypass writes or fine-grained locking that raise proof complexity, limiting its performance and scalability.
More broadly, \framework targets sequential functional correctness and crash safety in safe Rust, and does not yet support concurrent correctness, liveness, or unsafe low-level code.
Future work can extend the DSL so developers track shared-state access with ghost permissions~\cite{lattuada2023verus} and specify linearization points for concurrent operations~\cite{10.1145/78969.78972,zou2019atomfs}.
It can also support liveness proofs showing that each operation eventually completes under fair scheduling~\cite{zou2024reffs}.

\section{Related Work}
\label{sec:related}

\myparagraph{LLM-generated systems.}
Recent LLM agents can construct complete system software, including C compilers~\cite{claude-c-compiler}, operating systems~\cite{vibeos}, analytical databases~\cite{wehrstein2026bespokeolap}, and model-serving engines~\cite{kamahori2026vibeserve}.
Specification-driven frameworks such as \spec~\cite{liu2026sysspec} and SpecDB~\cite{lou2026specdb} further use structured specifications to build file systems and customized databases.
However, these systems provide no formal correctness guarantees, whereas \framework produces a formally verified system.

\myparagraph{LLM-assisted verification.}
Beyond the system-level workflows, other work focuses on individual functions, modules, or standalone programs.
One line infers specifications or generates and repairs proofs for existing functions and data-structure modules~\cite{ma2025specgen,li2026osvbench,sun2026veristruct,yang2026exverus}, while another co-generates code and proofs in a verification loop for standalone programs and benchmarks~\cite{sun2024clover,aggarwal2024alphaverus,bursuc2025benchmark,ye2026verina,gloeckle2026wybecoder}.
In contrast, \framework generates and continuously evolves an entire verified system from its structured DSL.

\myparagraph{Correct-by-construction program synthesis.}
This approach relies on formal languages and derivation rules to guarantee that synthesized code meets its specification, using constrained search~\cite{padhi2023sygus,polikarpova2016synquid}, deductive synthesis~\cite{polikarpova2019suslik,watanabe2021certifyingsynthesis}, or explicit refinement~\cite{delaware2015fiat,srinivas1995specware}.
For file systems, Cogent~\cite{amani2016cogent} verifies translation from a restricted language, yet still requires manual implementation and proofs.
Instead, \framework automates code and proof generation, reducing manual effort while retaining machine-checked guarantees.

\section{Conclusion}
\label{sec:conclusion}
This paper presents \framework, a framework for generative verified systems that co-generates code, formal specifications, and proofs from its DSL.
Our case study with \sys shows that \framework can build and evolve a file system verified for functional correctness and crash safety with substantially less manual effort.
More broadly, proving a system as it is built points to a future where formal verification moves from a costly afterthought to a routine part of systems engineering.

\bibliographystyle{plain}

\bibliography{ref}

\end{document}